\documentclass[aps,prl,print,twocolumn, footinbib,superscriptaddress]{revtex4-2}
\usepackage{microtype}
\usepackage{amssymb,amsmath}
\usepackage{graphicx}
\usepackage{color}
\usepackage{listings}
\usepackage{float}
\usepackage{wrapfig}
\usepackage{amsmath}
\usepackage{gensymb}
\usepackage{soul}
\usepackage{chemmacros}

\usepackage{upgreek}
\usepackage{enumerate} 
\usepackage[linkcolor = blue, citecolor = blue, urlcolor = blue, colorlinks = true]{hyperref}

\usepackage{commath,amssymb}
\usepackage{ushort}
\usepackage{multirow}
\usepackage{cleveref}
\usepackage{epstopdf}

\crefname{equation}{Eq.}{Eqs.}
\crefname{figure}{Fig.}{Figs.}

\usepackage[separate-uncertainty]{siunitx}

\usepackage{hyphenat}
\usepackage{booktabs}

\usepackage{tabularx}
\usepackage{array}
\usepackage{makecell}
\setcitestyle{super,open={},close={}}

\newcommand{\affleiden}{\affiliation{\small Huygens-Kamerlingh Onnes Laboratory, Leiden University, P.O. Box 9504, 2300 RA Leiden, The Netherlands}}
\newcommand{\affbayreuth}{\affiliation{\small Experimentalphysik X, Physikalisches Institut, Universität Bayreuth, Bayreuth, Germany}}
\newcommand{\contribeq}{\thanks{These authors contributed equally to this work.}}

\mathcode`\,="213B 

\begin{document}

\title{{\Large\bf Shape Switching and Bistability in Freely-Jointed Magneto-Responsive Colloidal Structures}}

\author{Julio Melio}
\contribeq
\affleiden
\author{Jonas Elschner}
\contribeq
\affleiden
\affbayreuth
\author{Daniela J. Kraft}
\email[Corresponding email: ]{kraft@physics.leidenuniv.nl}
\affleiden

\date{\today}

\begin{abstract}
Flexible magnetic colloidal structures are a powerful model system for studying complex magnetic responses, but to date only semi-flexibility has been experimentally investigated in detail. 
Here, we employ a ring of four freely-jointed superparamagnetic particles to experimentally investigate their response to magnetic fields. We find stable diamond shapes in uniform static fields, and co-rotation with the field at low frequencies. Above a critical frequency two stable diamond conformations emerge, between which spontaneous switching can occur. We elucidate the switching dynamics using a stepwise rotation field, and map the experimentally observed reorientations and shape-switching to a point-dipole model. Our results reveal the importance of topological constraints and can be used for developing soft reconfigurable materials at the colloidal length scale.

\end{abstract}

\maketitle

Magnetic colloidal particles are a versatile model system for investigating and controlling the assembly and dynamics of microscale structures relevant to many applications~\cite{Martin2013,Dobnikar2013,Du2013,Byrom2014,Han2017,Spatafora-Salazar2021, basuAssemblyManipulationResponsive2023, Camacho2025}.
Already, assemblies of unconnected magnetic particles exhibit complex behavior, including assembly into (a)symmetric (rotating) clusters~\cite{Tierno2007}, chains~\cite{Petousis2007} and rings~\cite{yanColloidalRibbonsRings2013}, the design of foldable structures~\cite{hanSequenceencodedColloidalOrigami2017} and microswimmers~\cite{hanActiveReversibleSwimming2020}  and transport of nonmagnetic particles~\cite{Maier2016}. Connecting magnetic colloids into flexible structures using polymers~\cite{Byrom2014, Spatafora-Salazar2021, Yang2020}  or capillary bridges~\cite{bhartiNanocapillaritymediatedMagneticAssembly2015} can greatly enrich the response of the resulting magneto-flexible structure and provide control over their deformations in response to external magnetic fields. 
Such systems have been used for creating magnetically propelled microswimmers~\cite{Dreyfus2005,Yang2020} and for studying complex chain dynamics, including folding, wagging and coiling under time-dependent magnetic fields~\cite{Kuei2017,Yang2020,Spatafora-Salazar2023}. 

However, previous experimental studies of the dynamics of connected magnetic colloids have predominantly focused on \textit{semiflexible} structures, in which the deformation by the magnetic field is opposed by elastic bending. 
In contrast, freely-jointed structures would be able to undergo large conformational changes without being limited by an elastic energy
penalty. Moreover, design of a fixed topology of the structure provides an additional means to limit and control the possible rearrangements in response to the field, opening up the possibility to integrate specific conformations and switching between them. We recently introduced such freely jointed magnetic microstructures using superparamagnetic colloidal particles connected by surface-mobile DNA linkers~\cite{Melio2026}. Their detailed behavior in response to magnetic fields, however, is experimentally essentially unexplored. 

Here, we study the response of a freely jointed magnetic structure to uniform and rotating magnetic fields using a ring of four spheres. While static fields induce a single stable, diamond-shaped conformation that minimizes the dipolar interactions, we demonstrate that the competition of magnetic interactions, thermal fluctuations, and viscous drag leads to frequency-dependent bistability and spontaneous shape switching in rotating fields. The reorienting and restructuring dynamics can be matched to a dipole-based model.

\begin{figure*}
    \centering
    \includegraphics[width=0.8\linewidth]{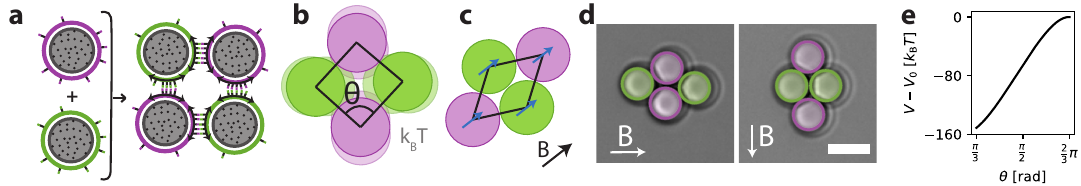}
    \caption{\textbf{Stable conformations in uniform static magnetic fields.} \textbf{(a)} Schematic representation of the particle assembly into a freely jointed $2\times2$ structure. The particles are made of iron oxide nanoparticles embedded in a silica matrix, and coated with a lipid bilayer that is functionalized with surface mobile linker DNA strands. Different colors indicated different DNA linkers, where green and purple are complementary linkers that can form a bond.
    \textbf{(b)} The flexible $2\times2$ structure changes its shape when subjected to thermal fluctuations. Bond network (black lines) and opening angle $\theta$ are indicated. 
    \textbf{(c)} Schematic and \textbf{(d)} brightfield microscopy images of the structure in a static magnetic field $\vec{B}$ (direction indicated with an black/white arrow).
    Scalebar is \SI{3}{\micro\meter}.
    \textbf{(e)} Magnetic potential energy $V(\theta)$ for a 2$\times$2 structure aligned with the field.
    }
    \label{fig:fig1}
\end{figure*}

\textbf{A freely jointed colloidal ring structure in a static field.}
To investigate how freely jointed structures respond to magnetic fields, we 
assemble four colloidal particles using DNA linkers into a flexible ring.
Our building blocks are $2r=$\SI{2.54(9)}{\micro\meter} superparamagnetic silica particles (Microparticles GmbH) functionalized with surface mobile DNA linkers (Sec.~\ref{sec:methods}~\cite{supplemental}\nocite{verweij_brownian_2023,Barkley2020,Hilding1921})\cite{Melio2026}. Complementary DNA linkers bind particles strongly and specifically, while remaining mobile in the bilayer, thereby allowing rearrangements of the particles relative to one another. We use optical tweezers to assemble them into the square structure as depicted in Fig.~\ref{fig:fig1}a. The absence of diagonal bonds leaves a single floppy degree of freedom, allowing the structure to thermally fluctuate between a square and a diamond configuration in two perpendicular directions (Fig.~\ref{fig:fig1}b)~\cite{Melio2024}. 

The application of a static, uniform magnetic field $|\vec{H}|=\SI{0.88}{\kilo\ampere\per\meter}$ induces magnetic dipole moments in the particles. In response, the square structure adopts a diamond conformation whose long axis is aligned with the field (Figs.~\ref{fig:fig1}c,d and Supplementary Video 1). Rotating the field direction by 90$^{\circ}$ triggers a shape switch into the perpendicular diamond configuration, indicating that this is the energy-minimizing conformation. 

We can understand this shape-switching by approximating the particles as freely jointed hard spheres which possess induced point dipoles that are aligned with the external magnetic field (Sec.~\ref{sec:potential_energy}~\cite{supplemental}). The magnetic potential energy then depends only on the internal opening angle $\theta \in [\pi/3,2\pi/3]$
(Fig.~\ref{fig:fig1}b), the boundary values of which are set by the geometric constraints stemming from the spherical particles (Fig.~\ref{fig:fig1}c): 
$$V(\theta) = -\frac{\mu_0m^2}{16\pi r^3}\Big[6\cos^2\Big(\frac{\theta}{2}\Big)-2+\frac{2}{16\cos^3(\frac{\theta}{2})}-\frac{1}{16\sin^3(\frac{\theta}{2})}\Big]$$
with $\mu_0=\SI{1.26}{\micro\newton\per\ampere\squared}$ the vacuum permeability and $m=\chi (4/3)\pi r^3H=\SI{6.7}{\femto\ampere\meter\squared}$ the magnetic moment with $\chi=0.8825$.
The potential has a minimum at $\theta=\pi/3$, which corresponds to the experimentally observed diamond configuration with the long axis aligned with the field. 

\begin{figure*}[t!]
    \centering
    \includegraphics[width=\linewidth]{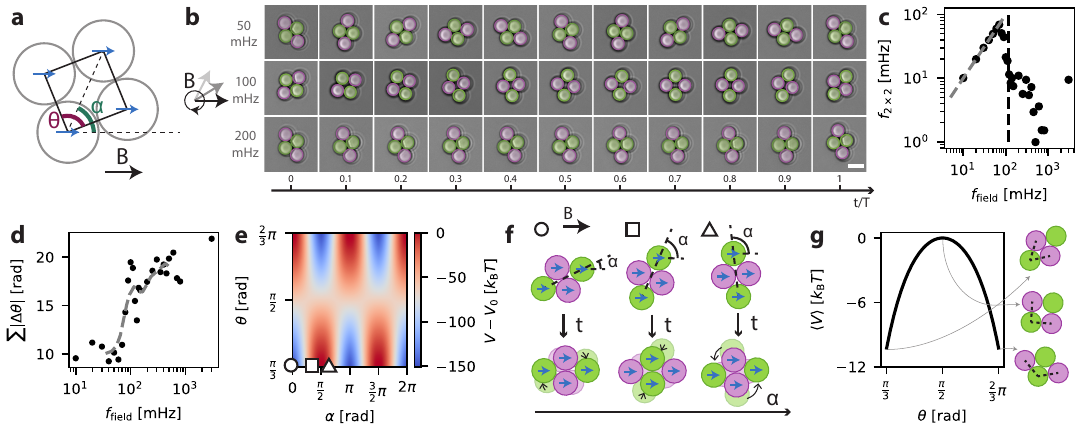}
    \caption{\textbf{Co-rotation, shape-switching, stable conformations and counter-rotations in a continuously rotating field}. 
    \textbf{(a)} Schematic illustrating $\alpha$
    and $\theta$.
    \textbf{(b)} Experimental brightfield microscopy snapshots of a $2\times2$ structure in a continuously rotating field at frequencies of \SI{50}{\milli\Hz}, \SI{100}{\milli\Hz}, and \SI{200}{\milli\Hz}.  Time axis is scaled with the full period $T$ of the applied field. Scalebar is \SI{3}{\micro\meter}.
    \textbf{(c)} Observed rotation frequency $f_{2\times2}$ of the flexible structure as function of the frequency of the applied magnetic field $f_\text{field}$. The critical rotation frequency $f_c$ is indicated with a vertical black dashed line.
    \textbf{(d)} The sum of the absolute changes in opening angle $\sum|\Delta\theta|$ during the measurement time as a function of external field frequency $f_\text{field}$. The dashed line is the running mean with 6 points.
    \textbf{(e)} Magnetic potential energy as function of $\alpha$ and $\theta$ (calculated from Eq.~\ref{eq:potential_2x2} with $r=\SI{1.27}{\micro\meter}$, $H=\SI{0.74}{\kilo\ampere\per\meter}$ (fitted from Fig.~\ref{fig:fig3}c), and $\chi=0.8825$).
    \textbf{(f)} Three possible events can occur depending on the phase lag $\alpha$: Co-rotation (left, $\alpha \approx 0, \pi$), shape-switching (middle, $\alpha \in [\pi/4,3\pi/4]$) and counter-rotation (right, $\alpha \in [3\pi/4,\pi]$). The situations depicted in (f) are indicated in (e) with the same-shaped marker.
    \textbf{(g)} The time-averaged magnetic potential for a magnetic 2$\times$2 structure in a rotating magnetic field $\langle V\rangle$ from Eq.~\ref{eq:time_averaged_potential}. }
    \label{fig:fig2}
\end{figure*}

\textbf{Rotating magnetic fields.} 
We next investigate how this equilibrium picture changes under continuous driving by applying a rotating magnetic field. 
To define the structure's alignment with respect to the field, we introduce a second parameter, $\alpha$, which is the angle between the (initially) longest diagonal of the structure and the magnetic field (Fig.~\ref{fig:fig2}a). In a static magnetic field, we always find stable conformations with $\theta=\pi/3$ and $\alpha=0$, i.\,e. alignment with the field. 

In a rotating magnetic field, in contrast, the behavior depends on the field frequency (Supplementary Video 2). 
At low frequencies, the structure always adopts the equilibrium configuration with $\alpha\approx 0$ and $\theta\approx \pi/3$, i.\,e. it assumes the diamond shape with the long axis aligned and co-rotating with the field (illustrated for $f_\text{field}=\SI{50}{\milli\hertz}$ in Fig.~\ref{fig:fig2}b, top row). The magnetic torque $\tau_m$ thus is balanced by the viscous torque arising from the rotation in the medium, $\tau_v=48\pi\eta r^3\omega$, with $\eta=\SI{e-3}{\pascal\second}$ the dynamic viscosity of water and $\omega=2\pi f_\text{field}$ the rotation frequency (Sec.~\ref{sec:torque}~\cite{supplemental}). The structure thereby completes a full rotation at the same time as the field (at $t/T=1$).

Increasing the rotation frequency near a critical value $f_c=\SI{1.3e2}{\milli\Hz}$ where the maximum magnetic torque $\tau_m$ balances the viscous torque $\tau_v$ (Sec.~\ref{sec:critical_rotation_frequency}~\cite{supplemental}), leads to the structure accumulating a phase lag $\alpha>0$. Once the phase lag becomes sufficiently large during a cycle, synchronous rotation breaks down and the structure temporarily stalls, completing only a partial (here, quarter) rotation during one field cycle ($f_\text{field}=\SI{100}{\milli\hertz}$, middle row, Fig.~\ref{fig:fig2}b). 
At still higher frequencies ($f_\text{field}=\SI{200}{\milli\hertz}$), 
the structure stops rotating and only undergoes small fluctuations around its initial orientation (bottom row, Fig.~\ref{fig:fig2}b). It is trapped in one of two bistable states.

We quantitatively capture this behavior by tracking the particle positions in time and measuring the rotation frequency of the structure $f_{2\times2}$ as a function of the applied field frequency $f_\text{field}$ (Fig.~\ref{fig:fig2}c). At frequencies below $f_c$, $f_{2\times2}\approx f_\text{field}$. The field-induced rotation slows down upon a further increase of the applied magnetic field rotation until only thermal fluctuations of the shape are left and rotations completely stall at about \SI{1}{\hertz}. A similar peak, albeit at a higher field frequency, was observed for non-connected pairs of magnetic colloids~\cite{Tierno2007} and single magnetic colloids~\cite{Janssen2009}.

Besides a field frequency-dependent rotation frequency, we also observe internal shape changes. We quantify them through the sum of absolute changes in the opening angle over a measurement time of \SI{2}{\min} as $\sum|\Delta\theta|$ (Fig.~\ref{fig:fig2}d). This accumulated shape change first remains constant, but then steeply increases at an $f_\text{field}$ close to the onset of the phase lag, before becoming roughly constant again, which suggests that phase lag and reconfigurations are related.

The origin of this behavior becomes clear when considering the magnetic energy landscape as a function of both $\alpha$ and $\theta$ (Fig. \ref{fig:fig2}e). Within the point-dipole approximation and assuming fixed bond lengths, the potential energy is given by Eq.~\ref{eq:potential_2x2}. Minima occur at $\theta=\frac{\pi}{3}$ and $\alpha=0,\pi, 2\pi,...$, corresponding to the field-aligned diamond configuration. Similarly, the maxima are located at $\theta=\frac{\pi}{3}$ and $\alpha=\frac{\pi}{2},\frac{3}{2}\pi,...$ which correspond to a diamond orientated with its long axis perpendicular to the field. 

With this energy landscape and the experimental observations, we identify the energy minimization pathways depending on the phase lag $\alpha$ (Figs.~\ref{fig:fig2}e,f, same-shaped markers indicate corresponding situations). For small deviations from the minima such as $\alpha\approx 0$ and $\theta=\pi/3$, the structure can relax by rotating toward the nearest minimum, i.\,e. by lowering $\alpha$. Above $\alpha = \pi/2$, rotation occurs towards higher values of  $\alpha$ implying a counter-rotation. For $\alpha\in[\pi/4,3 \pi/4]$, conformational switching becomes an alternative relaxation pathway because a change in $\theta$ can similarly lower the potential energy. While changing $\theta$ at constant $\alpha$ requires overcoming a maximum in the potential energy (SI Fig.~\ref{fig:si-fig4}~\cite{supplemental}), pathways where both $\theta$ and $\alpha$ change do not always pose energy barriers. 

At high driving frequencies, the structure does not rotate with the magnetic field  such that its conformational dynamics are governed by the time-averaged magnetic potential $$\langle V(\theta)\rangle=  -\frac{\mu_0m^2}{16\pi r^3}\Big(1+\frac{1}{32\cos^3(\frac{\theta}{2})}+\frac{1}{32\sin^3(\frac{\theta}{2})}\Big).$$ 
The resulting potential has two degenerate minima at $\theta=60^\circ$ and $120^\circ$, which correspond to the two orthogonal diamond conformations, rendering the structure bistable.

\textbf{Controlled shape changes.}
\begin{figure*}[t!]
    \centering
    \includegraphics[width=\linewidth]{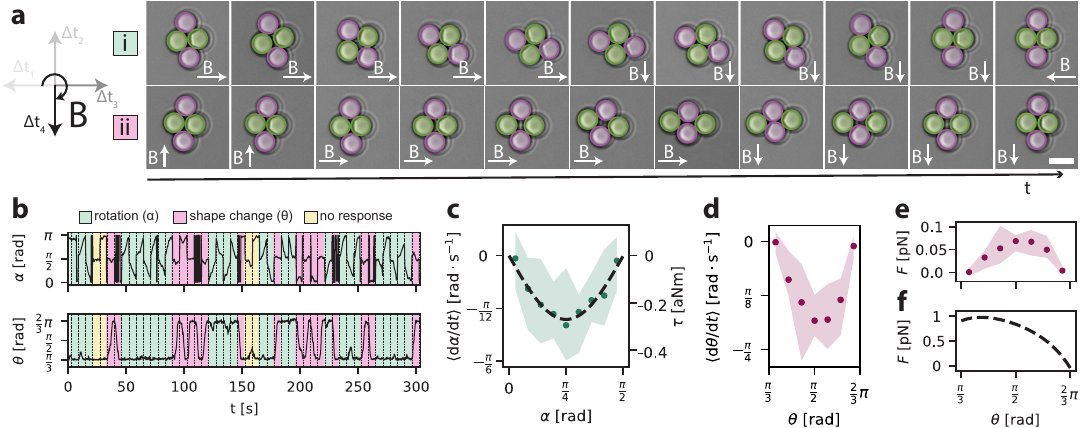}
    \caption{\textbf{Reconfiguration in a stepwise rotating magnetic field}. \textbf{(a)} Brightfield snapshots of (i) a rotation event and (ii) a shape-change event upon a $\frac{\pi}{2}$ change in magnetic field direction. Time between frames \SI{1.25}{\second}. Scalebar is \SI{3}{\micro\meter}. Color indicates DNA functionalization. 
    \textbf{(b)} Time traces of the phase lag $\alpha$ and opening angle $\theta$; vertical dashed lines indicate field switches with a frequency of \SI{0.16}{\hertz} (one full rotation at \SI{40}{\milli\hertz}), and colors indicate rotations, conformational switches, and no response.  
    \textbf{(c)} Mean angular change over time $\langle \mathrm{d}\alpha/\mathrm{d} t\rangle$ (left axis) and magnetic torque $\tau$ around the center of mass (right axis) as a function of $\alpha$, obtained for both diamond configurations ($\theta=60\pm10\degree$ ($\mathrm{d}\alpha/\mathrm{d}t$) and $\theta=120\pm10\degree$ ($-\mathrm{d}\alpha/\mathrm{d}t$)). The dashed line shows the dipole-model prediction from Eq.~\ref{eq:dipolar_torque_diamond_config}, fitted with the magnetic field strength as the only free parameter, yielding $H=\SI{0.74}{\kilo\ampere\per\meter}$.
    \textbf{(d)} Mean conformational rate $\langle \mathrm{d}\theta/\mathrm{d}t\rangle$ as a function of $\theta$, obtained for aligned and perpendicular orientations ($\alpha<10\degree\lor\alpha>170\degree$ ($\mathrm{d}\theta/\mathrm{d}t$) and $80\degree<\alpha<100\degree$ ($-\mathrm{d}\theta/\mathrm{d}t$)).
    \textbf{(e)} Drag force calculated from $\langle \mathrm{d}\theta/\mathrm{d} t\rangle$ using Eq.~\ref{eq:force_2x2_theta_2_exp}. 
    \textbf{(f)} Magnetic force calculated from the dipole-based model using Eq.~\ref{eq:force_2x2_theta_2_model}.
    The shaded regions in (c), (d) and (f) indicate the 25\textsuperscript{th} and 75\textsuperscript{th} quantiles.}
    \label{fig:fig3}
\end{figure*}
Under continuous rotation, the phase lag and thus the competition between rotational and conformational relaxation cannot be controlled directly. We therefore apply a stepwise rotating field, advancing its direction by $\pi/2$ at each step (Fig.~\ref{fig:fig3}a). A structure initially in an energy minimum is thereby placed near a maximum of the energy landscape, from which it can relax either by rigid-body rotation or by switching to the opposite diamond conformation. Representative examples of both pathways following a $\pi/2$ field step are shown in Fig.~\ref{fig:fig3}a.

We characterize the relaxation pathway through the orientation angle $\alpha$ and opening angle $\theta$ and indicate the field-switching times with vertical dashed lines (Fig.~\ref{fig:fig3}b). Because the magnetic potential is $\pi$-periodic in $\alpha$, we fold all orientations onto the interval $0\leq\alpha<\pi$. Every switch in the field direction instantaneously shifts $\alpha$ by $\pi/2$. We find that the orientation predominantly resides near $\alpha=0$, $\pi/2$, and $\pi$, corresponding to parallel, perpendicular, and antiparallel alignment with the field, while $\theta$ remains near $\pi/3$ or $2\pi/3$, the two diamond conformations. Continuous changes in $\alpha$ identify rotations (green), changes in $\theta$ identify conformational switching (red), and intervals in which both angles remain constant correspond to no changes in orientation or conformation (yellow). 

To quantify the rotational and conformational relaxation, we measure the changes in $\Delta\alpha$ and $\Delta\theta$ relative to their initial values, as a function of the time after the field switch $\tau$ (SI Fig.~\ref{fig:si-fig3}~\cite{supplemental}). 
$\Delta\alpha$ approaches $-\frac{\pi}{2}$, $0$, or $\frac{\pi}{2}$, corresponding to clockwise rotation, no rotation, and anticlockwise rotation, respectively. Similarly, the change in conformation $\Delta\theta$ approaches $-\frac{\pi}{3}$, $0$ and $\frac{\pi}{3}$, corresponding to the conformational change from one diamond to the other diamond configuration ($\Delta\theta\approx\frac{\pi}{3}$ or $\Delta\theta\approx-\frac{\pi}{3}$) or to no change ($\Delta\theta\approx0$). 
The rates $\mathrm{d}\alpha/\mathrm{d}t$ and $\mathrm{d}\theta/\mathrm{d}t$ are comparable for each of the relaxation pathways (SI Fig.~\ref{fig:si-fig3}~\cite{supplemental}), consistent with the magnetic forces being determined primarily by the instantaneous orientation and conformation in the field. However, the onset times vary significantly because of the weak restoring forces near the extrema of the magnetic potential (Fig.~\ref{fig:fig3}e).

\textbf{Comparison with the dipole model.}
We use the measured relaxation dynamics to infer the magnetic torque and compare it with the point-dipole model. Because the dynamics are overdamped, the magnetic torque is balanced by viscous drag, allowing it to be inferred directly from the measured mean angular velocity $\langle \mathrm{d}\alpha/\mathrm{d}t\rangle$ (Eq.~\ref{eq:exp_torque}).

For rotational events, we select diamond configurations,
bin the data by $\alpha$, and determine the mean angular velocity $\langle \mathrm{d}\alpha/\mathrm{d}t\rangle$ in each bin (Fig.~\ref{fig:fig3}c). The angular velocity vanishes near $\alpha=0$ and $\pi/2$ and reaches its largest value around $\alpha=\pi/4$, consistent with the angular dependence of the magnetic torque.  We obtain an expression for the corresponding dipolar torque from the angular derivative of the magnetic potential, $\boldsymbol{\tau}_{\mathrm{dipole}}=-(\partial V_{2\times2}/\partial\alpha)\hat{\mathbf e}_z$ (Eq.~\ref{eq:dipolar_torque_diamond_config}). Fitting this prediction to the experimental data with the field strength as the only free parameter gives $H=\SI{0.74}{\kilo\ampere\per\meter}$, in reasonable agreement with the independently measured value of \SI{0.88}{\kilo\ampere\per\meter}.

Similarly, we can find the force driving structural reconfigurations from $\langle\mathrm{d}\theta/\mathrm{d}t\rangle$. For this, we select aligned and perpendicular orientations and calculate the mean change in $\theta$ over time as a function of $\theta$ for seven equally spaced bins (Fig.~\ref{fig:fig3}d). A minimum of $\langle \mathrm{d}\theta/\mathrm{d} t\rangle$ is observed between $\theta=\frac{\pi}{2}$ and $\theta=\frac{2}{3}\pi$ which corresponds to the opening angle for which the shape change happens fastest.
We can then calculate the force for a shape change obtained from the dipole-based model using Eq.~\ref{eq:force_2x2_theta_2_model}, (Fig.~\ref{fig:fig3}e) and compare it to the experimentally inferred net force for this shape change using Eq.~\ref{eq:force_2x2_theta_2_exp}, (Fig.~\ref{fig:fig3}f). Comparing both panels, the shape of the curves are similar, but the magnitude of the forces are different. We attribute this difference to the interparticle friction that is present in experiments but not taken into account in the dipole-based model.

In summary, we assembled a freely-jointed ring of four superparamagnetic colloidal spheres that responds to external magnetic fields and quantitatively analyzed its response to static and time-varying fields in terms of dynamics of rotation and shape changes. 
Our work shows how freely jointed colloidal structures respond to static and rotating magnetic fields when a geometric constraint is present, opening a way for creating reconfigurable soft materials and shape-shifting microrobots on the thermal scale~\cite{juTechnologyRoadmapMicro2025}

\section{Author Contributions}
All authors designed the research and experiments, J.M. with a focus on freely jointed structures and J.E. with a focus on magnetic interactions, all with input from D.J.K.

\section{Acknowledgments}
We gratefully acknowledge funding from the European Research Council (ERC) under the European Union’s Horizon 2020 research and innovation programme through an ERC starting grant (DJK, No. 758383). We acknowledge fruitful discussions with Thomas M. Fischer about the tensor-based torque calculation, and thank Jeroen Mesman, Peter van Veldhuizen, Zaynab Abdulrazaq, Harry Visser, Raymond Koehler, Peter Numberi, as well as the Leiden Fine Mechanics and Electronic Departments for building the magnetic setup.

\section{Data Availability}
The data that support the findings of this article are publicly available on Zenodo at 10.5281/zenodo.24742481~\cite{dataset}.

\bibliography{references}

\end{document}


\title{{\Large\bf Shape Switching and Bistability in Freely-Jointed Magneto-Responsive Colloidal Structures}}

\author{Julio Melio}
\contribeq
\affleiden
\author{Jonas Elschner}
\contribeq
\affleiden
\affbayreuth
\author{Daniela J. Kraft}
\email[Corresponding email: ]{kraft@physics.leidenuniv.nl}
\affleiden

\date{\today}
\keywords{Thermal scale, Reconfigurability, Robotics, Optical Microscopy}

\maketitle

\section{Experimental details}
\subsection{Materials}
\subsubsection{Chemicals.}
1,2-dioleoyl-sn-glycero-3-phosphocholine (DOPC, \SI{25}{\gram\per\liter}), 1,2-dioleoyl-sn-glycero-3-phosphoethanolamine-N-[carboxy(polyethylene glycol)-2000] (ammonium salt) (DOPE-PEG(2000), \SI{10}{\gram\per\liter}), 23-(dipyrrometheneboron difluoride)-24-norcholesterol (TopFluor® Cholesterol, \SI{1}{\gram\per\liter}), and 1,2-dioleoyl-sn-glycero-3-phosphoethanolamine-N-(lissamine rhodamine B sulfonyl) (ammonium salt) (DOPE-Rhodamine, \SI{1}{\gram\per\liter}) were purchased from Avanti Polar Lipids.
All lipids were dissolved in chloroform at the specified concentrations and stored at \SI{-18}{\celsius}.
2-[4-(2-hydroxyethyl)-1-piperazinyl]ethanesulphonic acid (HEPES, $\geq 99.5\%$) was purchased from Carl Roth.
Sodium chloride (NaCl, extra pure) was purchased from Acros Organics.
Tetraethyl orthosilicate (TEOS, $\geq$~99\%), hydrochloric acid (HCl, 37\%) and chloroform (99.0--99.4\%) were purchased from Sigma Aldrich.
Ethanol ($\geq99.8\%$) was purchased from VWR.
Ammonium hydroxide solution (NH$_3$ in water, 28.0--30.0\%) was purchased from Honeywell.
All aqueous solutions were prepared with Milli-Q water (Milli-Q IQ 7000).\\

\subsubsection{Single-stranded DNA strands.} Single-stranded DNA (ssDNA) strands were purchased from Eurogentec as custom sequences, as specified in Table \ref{table:dna}. Strands ssI and ssI' were stored at a concentration of \SI{50}{\micro M} and strands ssBB, ssA, and ssA' were stored at a concentration of \SI{100}{\micro M} in buffer (\SI{200}{\milli M} NaCl, \SI{10}{\milli M} HEPES, pH~7.40) at \SI{-18}{\celsius}. Complementary sticky end sequences are indicated by use of the same letters for naming the strands, with and without primes.\\

\subsubsection{Superparamagnetic particles.} Particles consisting of a composite material of iron oxide nanoparticles dispersed in a silica matrix of size \SI{2.54(9)}{\micro\meter} with an iron oxide content of at least 25\% were purchased from Microparticles GmbH and stored in water at a concentration of 5 wt\% at \SI{4}{\celsius}.\\

\subsection{Methods}\label{sec:methods}
\subsubsection{Silica coating.} \label{sec:silica_coating}
The commercial superparamagetic colloids were coated with a silica layer following a Stöber process. For this, \SI{250}{\micro\liter} of stock particles (5\% w/w) and \SI{750}{\micro\liter} ammonia (28--30\%) were added to \SI{5}{\milli\liter} of ethanol (96\%). Then, \SI{25}{\micro\liter} of TEOS was added and the mixture was put in an ultrasonication bath for \SI{3}{\hour}. Subsequently, another \SI{25}{\micro\liter} of TEOS was added and the mixture was left in the ultrasonication bath for another \SI{2}{\hour}. Then, the particles were washed 2 times in ethanol and 2 times in water.

\begin{table*}
\begin{tabular}{ l|l } 
 ssDNA & Sequence \\
 \hline
 ssBB & \makecell[l]{5'-TCG-TAA-GGC-AGG-GCT-CTC-TAG-ACA-GGG-CTC-TCT-GAA-TGT-\\GAC-TGT-GCG-AAG-GTG-ACT-GTG-CGA-AGG-GTA-GCG-ATT-TT-3'} \\
 \hline
 ssA & \makecell[l]{Double Stearyl-HEG-5'-TT-TAT-CGC-TAC-CCT-TCG-CAC-AGT-CAC-CTT-CGC-ACA-GTC-ACA-\\TTC-AGA-GAG-CCC-TGT-CTA-GAG-AGC-CCT-GCC-TTA-CGA-\textit{CCT-ACT-TCT-AC}-3'-6FAM} \\
 \hline
 ssA' & \makecell[l]{Double Stearyl-HEG-5'-TT-TAT-CGC-TAC-CCT-TCG-CAC-AGT-CAC-CTT-CGC-ACA-GTC-ACA-\\TTC-AGA-GAG-CCC-TGT-CTA-GAG-AGC-CCT-GCC-TTA-CGA-\textit{GTA-GAA-GTA-GG}-3'-Cy3} \\
 \hline
 ssI & \makecell[l]{Double Stearyl-HEG-5'-TT-TAT-CGC-TAC-CCT-TCG-CAC-AGT-CAA-TCT-AGA-\\GAG-CCC-TGC-CTT-ACG-A-3'} \\
 \hline
 ssI' & \makecell[l]{5'-TCG-TAA-GGC-AGG-GCT-CTC-TAG-ATT-GAC-TGT-GCG-AAG-GGT-AGC-GAT-TTT-3'} \\
\end{tabular}
\caption{Overview of single-stranded DNA strand sequences. ssA and ssA' are hybridized to form the inert double-stranded DNA strands for steric stabilization. ssBB with either ssA or ssA' are hybridized to form the linker double-stranded DNA with a sticky single-stranded end (indicated in italic). The sticky ends from ssA and ssA' are complementary.}
\label{table:dna}
\end{table*}

\subsubsection{Lipid bilayer coating.} \label{sec:lipid_bilayer_coating}
The particles are coated with a lipid bilayer following the procedure of Ref.~\citenum{Melio2024}. Briefly, a lipid mixture consisting of 98.8~mol\% DOPC, 1~mol\% PEG2000-DOPE, and 0.2~mol\% of either DOPE-Rhodamine or TopFluor-Cholesterol for labeling was vacuum dried for at least \SI{2}{h}. Then, buffer (\SI{10}{\milli M} HEPES, \SI{50}{\milli M} NaCl, pH~7.40) was added to reach a lipid concentration of \SI{0.5}{\gram\per\liter}. The lipid mixture was extruded 21 times through a \SI{50}{\nano\meter} pore sized filter to obtain small unilamellar vesicles (SUVs). This SUV mixture was added to the particle solution in an area ratio SUV to particle of 23 to form a lipid bilayer on the surfaces of the colloidal particles (CSLBs).\\

\subsubsection{DNA hybridization.}
DNA was hybridized by diluting equimolar amounts of ssDNA in buffer (\SI{200}{\milli M} NaCl, \SI{10}{\milli M} HEPES, pH~7.40), heating it to \SI{94}{\celsius} for 30 minutes in an oven (Memmert UFE 500), and allowing it to cool down slowly overnight by turning off the heating. Inert double stranded DNA (dsDNA) used for steric stabilization was obtained by mixing strands ssI and ssI' to form dsI.
Linker dsDNA was obtained by mixing strands ssA and ssA' with the backbone strand ssBB to get dsDNA linkers A or A'
with complementary single-stranded sticky ends of 11 base pairs indicated in italic in Table~\ref{table:dna}.\\

\subsubsection{Particle functionalization and assembly}
The hybdridized dsDNA strands were subsequently added to the CSLB dispersion. All DNA strands are equipped with a hydrophobic anchor that inserts itself into the lipid bilayer, while the other side points outwards; dsI was added for steric stabilization. Linker DNA strands with complementary sticky ends dsA and dsA' were added to differently batches of particles, fluorescently labeled by either Rhodamine or TopFluor for the purpose of distinguishing them by confocal microscopy. A nominal concentration of \SI{e05}{\per\micro\meter\squared} for dsI and 200-\SI{800}{\per\micro\meter\squared} for dsA and dsA' was obtained, assuming that all added DNA inserted into the bilayer.

The particles were placed into a custom made sample holder with glass slides on top and bottom that were coated with a brushlike layer of poly(acryl amide) to prevent sticking. The particles sedimented due to the density difference with the aqueous medium. The size of the particles ensured quasi-2D motion with very small $z$-motion. Particles were assembled by bringing them in contact using a custom-built optical tweezer setup (\SI{1064}{\nano\meter} laser, Laser QUANTUM).

\subsubsection{Data acquisition.} The samples were imaged with an inverted microscope (Nikon Ti-E) equipped with a Nikon A1R confocal scanhead with Galvano and resonant scanning mirrors to identify the functionalization of the particles. A 60$\times$ water immersion objective (NA = 1.2) was used to image the sample. Lasers of \SI{488}{\nano\meter} and \SI{561}{\nano\meter} wavelength were used to excite the TopFluor®-Cholesterol and Rhodamine dyes, respectively. The excitation light was passed through a quarter wave plate to prevent polarization of the dyes and the emitted light was separated by 500–\SI{550}{\nano\meter}, and 565–\SI{625}{\nano\meter} filters to identify a different DNA functionalization in each channel.

The particle positions were obtained from brightfield microscopy videos taken at a frame rate of 5 frames per second using a least-square fit of a Mie scattering based model implemented in python package Holo\-Py~\cite{Melio2024,Barkley2020,Verweij2023}.
The size of a pixel corresponds to \SI{110}{\nano\meter} and the sub-pixel tracking resolution was found to be on the order of 10-\SI{20}{\nano\meter}~\cite{Melio2024}.\\

\subsubsection{Magnetic actuation.}
The custom-built magnetic coil setup consisted of two coil pairs able to independently apply magnetic fields in the $x$- and $y$-direction parallel to the observation plane. Each coil was fabricated from copper wire (diameter \SI{0.3}{\milli\meter}) with an approximate winding number of 650. Both coil pairs were connected to a custom Howland current amplifier connected to a function generator (Agilent 33500B series).
A \SI{2}{\volt}$_\mathrm{pp}$ input signal as used in the here presented experiments corresponded to a magnetic field of \SI{0.88}{\kilo\ampere\per\meter} (measured with a PCE-MFM 3000 magnetic meter, PCE Instruments).
The direction of the magnetic field is not recorded during experiments; in ($\pi/2$)-rotating fields (Fig.~\ref{fig:fig3}), we know the field direction up to $\pi$ from observing the colloidal structure.

\begin{figure}
    \centering
    \includegraphics[width=0.65\linewidth]{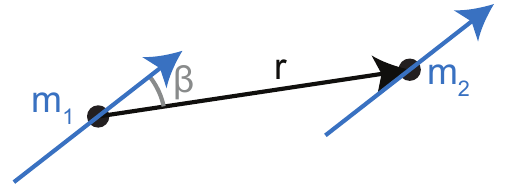}
    \caption{\textbf{Dipole-dipole interactions.} Two dipoles with magnetic dipole moments $\vec{m}_1$ and $\vec{m}_2$ and a position vector $\vec{r}$ connecting the two dipoles. We define the angle between $\vec{m}_1=\vec{m}_2=\vec{m}$ and $\vec{r}$ as $\beta$.}
    \label{fig:si-fig1}
\end{figure}

\section{Theoretical details}

\subsection{Magnetic potential energy of a 2$\times$2 structure.}\label{sec:potential_energy}
Upon applying an external magnetic field $\vec{B}$, the superparamagnetic particles obtain a magnetic dipole moment $\vec{m}$, which we approximate as a point dipole. The potential between two dipoles with equal dipole moments $\vec{m}_1=\vec{m}_2=\vec{m}$, distance $\vec{r}$ and $\beta$ the angle between $\vec{m}$ and $\vec{r}$ (Fig. \ref{fig:si-fig1}) is given by
\begin{equation}
    \begin{split}
    V_\text{dipoles} &= -\frac{\mu_0}{4\pi|\vec{r}|^3}\big(3(\vec{m}_1\cdot\hat{r})(\vec{m}_2\cdot\hat{r})-\vec{m}_1\cdot\vec{m}_2\big)\\
    &\quad-\mu_0\frac{2}{3}\vec{m}_1\cdot\vec{m}_2\delta(\vec{r})\\
    &= -\frac{\mu_0m^2}{4\pi|\vec{r}|^3}(3\cos^2{\beta}-1),
    \end{split}
\end{equation}
where $\mu_0$ is the vacuum magnetic permeability and $\hat{e}_r=\frac{\vec{r}}{|\vec{r}|}$ (we assume $|\vec{r}| = r \neq 0$). The magnetic force between two dipoles is thus given by
\begin{equation}
    \begin{split}
        \vec{F} &= -\vec{\nabla}V = -\frac{\partial V}{\partial r}\hat{e}_r - \frac{1}{r}\frac{\partial V}{\partial \beta} \hat{e}_\beta\\
        &= \frac{3\mu_0m^2}{4\pi r^4}\Big((1-3\cos^2{(\beta)})\hat{e}_r-\sin{(2\beta)}\hat{e}_\beta\Big),
    \end{split}
    \label{eq:force_dipoles}
\end{equation}
where $\hat{e}_r$ and $\hat{e}_\beta$ are the radial and tangential unit vectors, respectively.

\begin{figure}
    \centering
    \includegraphics[width=0.6\linewidth]{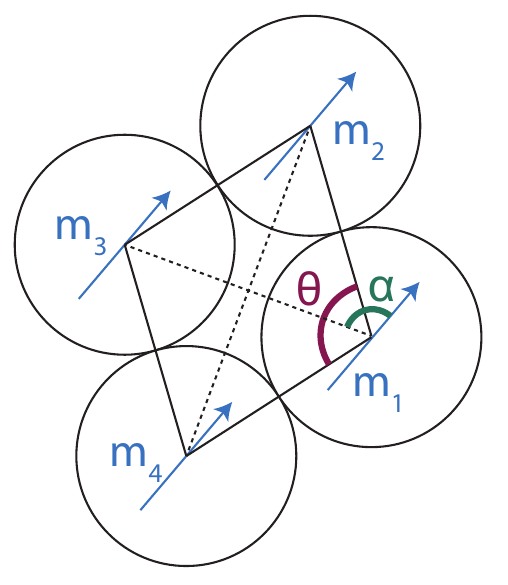}
    \caption{\textbf{Angle definition $\mathbf{2\times2}$ structure.} A $2\times2$ structure where the bond network is indicated in solid black lines. Each particle $i$ has a magnetic dipole $\vec{m}_i=\vec{m}$. The angle $\alpha$ is defined between $\vec{m}$ and the diagonal connecting particles 1 and 3. The angle $\theta$ is the opening angle of the structure and can vary from $60\degree$ to $120\degree$.}
    \label{fig:si-fig2}
\end{figure}

We model the freely-jointed $2\times2$ structure as illustrated in the schematic shown in Fig.~\ref{fig:si-fig2}. We assume the induced point-dipoles in all four particles to be equal and instantly aligning their direction to the external field. We approximate the bond length between particles to be fixed, which is a reasonable approximation since bond length fluctuations are on the scale of tens of nanometers~\cite{Melio2024}, much smaller than the structure's shape changes which happen on the micrometer scale. The four particles have radius $r$ implying that the distance between bound particle pairs is equal to $2r$. The distance between particles 1 and 3 is given by $r_{1,3}=4r\cos{\frac{\theta}{2}}$ and the distance between particles 2 and 4 is given by $r_{2,4}=4r\sin{\frac{\theta}{2}}$. The alignment with respect to the field and the overall conformation can be described by the angles $\alpha$ and $\theta$, respectively (Fig.~\ref{fig:si-fig2}). 

The magnetic potential of a $2\times2$ structure can then be obtained by adding all pairwise dipole contributions as
\begin{equation}
    \begin{split}
        V_{2\times2} = &-\frac{\mu_0m^2}{16\pi r^3}\Big(3\cos^2{(\alpha-\frac{\theta}{2})}+3\cos^2{(\alpha+\frac{\theta}{2})}\\&-2+\frac{3\cos^2{(\alpha)}-1}{16\cos^3{(\frac{\theta}{2})}}+\frac{3\sin^2{(\alpha)}-1}{16\sin^3{(\frac{\theta}{2})}}\Big).
    \end{split}
    \label{eq:potential_2x2}
\end{equation}

 A plot of $V_{2\times2}(\alpha,\theta)$ as function of the two angles $\alpha$ and $\theta$ is shown in Fig.~\ref{fig:fig2}e.

In fast-rotating magnetic fields, the structure cannot follow and instead experiences a time-averaged magnetic potential, which can be obtained by averaging over the phase lag $\alpha$ as
\begin{equation}
    \begin{split}
        \langle V_{2\times2}\rangle &= \frac{1}{2\pi}\int_0^{2\pi}V_{2\times2}\mathrm{d}\alpha\\
        &=-\frac{\mu_0m^2}{16\pi r^3}\Big(1+\frac{1}{32\cos^3(\frac{\theta}{2})}+\frac{1}{32\sin^3(\frac{\theta}{2})}\Big).
    \end{split}
    \label{eq:time_averaged_potential}
\end{equation}
This potential is plotted in Fig.~\ref{fig:fig2}g.

\subsection{Drag force.}
For a spherical particle in absence of a substrate, the drag force is given by $\vec{F}_{\text{drag, bulk}}=-6\pi\eta r\vec{v}$ with $\eta$ the viscosity, $r$ the particle radius and $\vec{v}$ the velocity. Hydrodynamic interactions with the substrate are taken into account using a prediction by Faxén~\cite{Hilding1921} where 
\begin{equation}
  \begin{split}
        \vec{F}_\text{drag}&= f(h) \vec{F}_{\text{drag, bulk}}\\
        &=1/\big(1-(9/16)\gamma+(1/8)\gamma^3\\
        &\quad-(45/256)\gamma^4-(1/16)\gamma^5\big)\vec{F}_{\text{drag, bulk}},
    \label{eq:drag}
    \end{split}
\end{equation}
with $\gamma=r/(h+r)$ and $h$ the distance between the substrate and the particle. Here, we assume a distance of \SI{42}{\nano\meter} which corresponds to the gravitational height. 

\begin{figure*}
    \centering
    \includegraphics[width=0.75\linewidth]{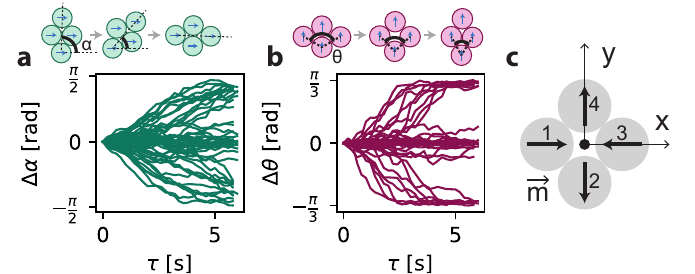}
    \caption{\textbf{Time evolution of orientation and conformation after a $\pi/2$ switch in the field direction}. The change in \textbf{(a)} $\alpha$ and \textbf{(b)} $\theta$ after a field direction switch relative to their initial value as a function of the time after the field switch $\tau$. The onset time varies but the slopes $\Delta\alpha$ and $\Delta\theta$ are similar, indicating that the rotation and conformational dynamics are determined by the potential energy landscape. \textbf{(c)} The reconfiguration mode vector $\vec{m}$.}
    \label{fig:si-fig3}
\end{figure*}

\subsection{Torque for a rotating 2$\times$2 structure.} \label{sec:torque}
To calculate the magnetic torque around the center of mass experienced by a rotating 2$\times2$ structure, we assume that the torque is balanced by the drag force. For a given angular velocity of the structure, the velocity of particle $i$ at $\vec{d}_i=(x_i,y_i)$ from the center of mass scales with the distance from the center of mass, $d_i=\sqrt{x_i^2+y_i^2}$. For equal particle radii $r$, the torque can then be calculated as
\begin{equation}
    \begin{split}
        \vec{\tau}_\text{exp} &= \sum_{i=1}^4\vec{\tau}_i = \sum_{i=1}^4\vec{d}_i\times\vec{F}_{\text{drag},i} = \sum_{i=1}^4d_iF_{\text{drag},i}(\pm\hat{e}_z)\\
        &= 6\pi\eta r f(h) \sum_{i=1}^4d_iv_i(\pm\hat{e}_z) ,
    \end{split}
\end{equation}
where $\hat{e}_z$ is the unit vector in $z$-direction, defined as the normal vector of the substrate, and the minus or plus sign is chosen for clockwise or counterclockwise rotation, respectively.
For a diamond conformation ($\theta\approx\frac{\pi}{3}$), two particles touch and thus have a distance of $r$ from the center of mass while the other two particles are located at $\sqrt{3}r$ from the center of mass. Furthermore, we can express the velocity of particle $i$ in terms of $v_i=(\mathrm{d}\alpha/\mathrm{d}t) d_i$. The torque around the center of mass then becomes: 
\begin{equation}
    \begin{split}
        \vec{\tau}_\text{exp} &=  6\pi\eta r f(h)\frac{\mathrm{d}\alpha}{\mathrm{d} t} \sum_{i=1}^4d_i^2\hat{e}_z\\
        &= 48\pi\eta r^3 f(h)\frac{\mathrm{d}\alpha}{\mathrm{d} t}\hat{e}_z.
    \end{split}
    \label{eq:exp_torque}
\end{equation}
We use Eq.~\ref{eq:exp_torque} to convert the experimentally measured $\langle \mathrm{d}\alpha/\mathrm{d}t \rangle$ into a torque which is plotted in Fig.~\ref{fig:fig3}c as a function of $\alpha$.

We can compare this result with the dipole-based model considering pure rotations, i.\,e. changes in $\alpha$ only while keeping $\theta$ fixed. For particle $i$, the force in the tangential direction is then given by $\vec{F}_i=-(\partial V_{2\times2}/\partial l_i)\hat{e}_t$, where $l_i$ is the arc length over which the particle has moved and $\hat{e}_t$ is the unit vector in tangential direction. Since $\partial l_i=\pm d_i\partial\alpha$ for a fixed radial distance $d_i$ and $\vec{r}_i\perp\hat{e}_t$, and again the minus and plus sign for clockwise and counterclockwise rotation, the total magnetic torque is given by
\begin{equation}
    \begin{split}
        \vec{\tau}_\text{dipole} &= \sum_{i=1}^4 \vec{d}_i\times\vec{F}_i = \sum_{i=1}^4d_iF_i(\pm\hat{e}_z)\\
        &= -\sum_{i=1}^4d_i\frac{\partial V_{2\times2}}{\partial l_i}(\pm\hat{e}_z)\\ 
        &= -\sum_{i=1}^4\Big(\pm\frac{\partial l_i}{\partial \alpha}\Big)\frac{\partial V_{2\times2}}{\partial l_i}(\pm\hat{e}_z)
        = -\frac{\partial V_{2\times2}}{\partial\alpha}\hat{e}_z,
    \end{split}
    \label{eq:torque_model}
\end{equation}
and using the result for the dipole-based potential from Eq.~\ref{eq:potential_2x2} we find
\begin{equation}
    \begin{split}
       \vec{\tau}_\text{dipole} 
        &= \frac{3\mu_0m^2}{8\pi r^3}\Big(\cos{(\alpha-\frac{\theta}{2})}\sin{(\alpha-\frac{\theta}{2})}\\
        &\quad+\cos{(\alpha+\frac{\theta}{2})}\sin{(\alpha+\frac{\theta}{2})}+\frac{1}{16}\frac{\cos{(\alpha)}\sin{(\alpha)}}{\cos^3{(\frac{\theta}{2})}}\\
        &\quad+\frac{1}{16}\frac{\cos{(\alpha+\frac{\pi}{2})}\sin{(\alpha+\frac{\pi}{2})}}{\sin^3{(\frac{\theta}{2})}}\Big)\hat{e}_z.
    \end{split}
    \label{eq:force_2x2_theta1}
\end{equation}

\begin{figure*}
    \centering
    \includegraphics[width=0.75\linewidth]{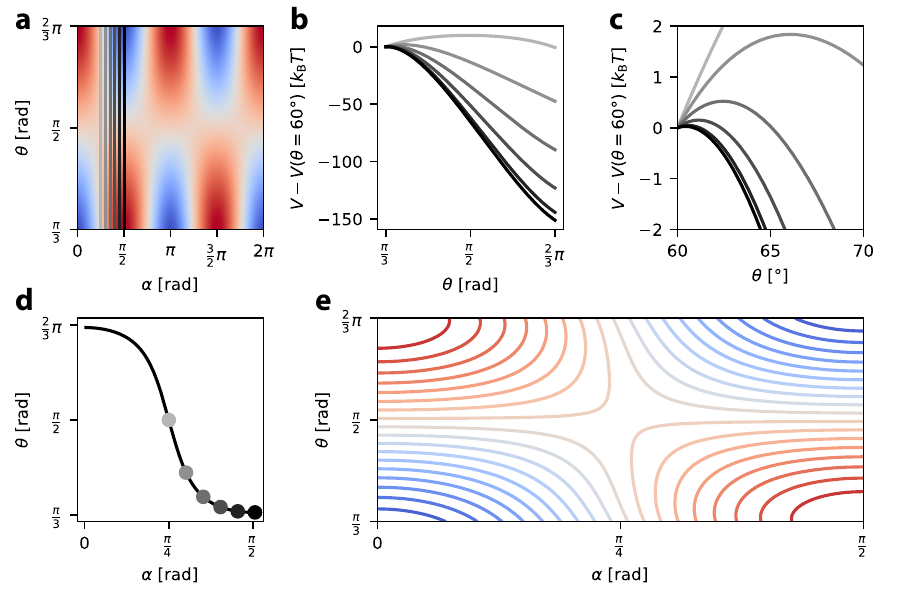}
    \caption{\textbf{Potential energy for constant values of $\alpha$}.  
     \textbf{(a)} Potential energy of a 2$\times$2 structures as a function of $\alpha$ and $\theta$. Colored lines indicate different values of $\alpha$, for which \textbf{(b,c)} the potential energy relative to $\alpha=60\degree$ is plotted. Panel c is plotted for small $\theta$. A maximum is visible for all selected values. \textbf{(d)} The ($\theta$-)location of the maximum in $V$ (which corresponds to zero force) as function of $\alpha$, following Eq.~\ref{eq:maximum_V_location}. \textbf{(e)} Equipotential lines on a zoom-in of $0<\alpha<\pi/2$ where the asymmetry is visible.}
    \label{fig:si-fig4}
\end{figure*}

Some rewriting of Eq.~\ref{eq:force_2x2_theta1} through trigonometric relationships allows for an easier interpretation:
\begin{equation}
    \begin{split}
        \vec{\tau}_\text{dipole} &= \frac{3\mu_0m^2}{8\pi r^3}\\
        &\quad\cdot \Big[\cos\theta + \frac{1}{32}\Big(\frac{1}{\cos^3(\frac{\theta}{2})} - \frac{1}{\sin^3(\frac{\theta}{2})}\Big)\Big]\\
        &\quad\cdot \sin(2\alpha)\hat{e}_z.
    \end{split}
    \label{eq:force_2x2_theta1_rearranged}
\end{equation}
The first factor contains only single-particle properties, the second factor depends only on the geometric arrangement of the particles, and the third factor stems from the orientation of the external magnetic field only. For the diamond configuration, i.\,e. $\theta=\frac{\pi}{3}$, this yields
\begin{equation}
    \vec{\tau}_\text{dipole} =\frac{\mu_0m^2}{96\pi r^3}(9+\sqrt{3})\sin{2\alpha}\hat{e}_z.
\label{eq:dipolar_torque_diamond_config}
\end{equation}

The result is used to fit the magnetic field strength $H=m/(\chi V)$, with $V=\frac{4}{3}\pi r^3$ the particle volume, from the experimental data yielding $H=\SI{0.74}{\kilo\ampere\per\meter}$. This is plotted as the dashed line in Fig.~\ref{fig:fig3}c.

\textbf{Alternative derivation:}
We can also obtain Eq.~\ref{eq:force_2x2_theta1_rearranged} using an alternative approach. Writing the magnetic dipolar interaction energy between particles at positions $\vec{r}_i$ and $\vec{r}_j$, with mutual displacement $\vec{r}_{ij} := \vec{r}_i - \vec{r}_j$ and distance $r_{ij} := |\vec{r}_{ij}|$, as
\begin{equation}
    V_{ij} = -\frac{\mu_0}{4\pi}(\chi V)^2 \vec{H}\cdot\vec{\nabla}_i\vec{H}\cdot\vec{\nabla}_i \frac{1}{r_{ij}}
\end{equation}
with $\vec{\nabla}_i$ the derivative with respect to $\vec{r}_i$, the force on particle $i$ by particle $j$ is given by
\begin{equation}
    \vec{F}_{ij} = -\vec{\nabla}_i V_{ij}.
\end{equation}
As all interactions are happening in the plane, the torque on particle $i$ by particle $j$ (with respect to the center of mass $\vec{r}_0$ of all particles) only has an out-of-plane component
\begin{equation}
    \tau_{ij} = \underline{\underline{\epsilon}}\mathbin{\cdot\cdot}\vec{r}_{i0}\vec{F}_{ij}
\end{equation}
where $\underline{\underline{\epsilon}} = \bigl(\begin{smallmatrix}0 & 1\\ -1 & 0\end{smallmatrix}\bigr)$ is the two-dimensional Levi-Civita tensor, $\vec{r}_{i0} := \vec{r}_i - \vec{r}_0$ is the distance of particle $i$ to the center of mass, and the double dot $\mathbin{\cdot\cdot}$ stands for the double tensor contraction. We then get the total torque on the structure by summing over all $i$ and $j \neq i$. A further calculation (where rearrangement of terms allows the elimination of $\vec{r}_{i0}$ by $\vec{r}_{ij}$) leads to the result
\begin{equation}
    \tau_\text{dipole} = \mathrm{Tr}(\underline{\underline{\epsilon}}\cdot\vec{H}\vec{H}\cdot\underline{\underline{Q}})
    \label{eq:torque_trace}
\end{equation}
with the real traceless symmetric, two-dimensional tensor
\begin{equation}
    \underline{\underline{Q}} = \frac{3\mu_0}{8\pi}(V\chi)^2\sum_i\sum_{j < i}\frac{2\vec{r}_{ij}\vec{r}_{ij} - r_{ij}^2\mathbb{1}}{r_{ij}^5}.
    \label{eq:quadrupole}
\end{equation}
Equations~\eqref{eq:torque_trace} and \eqref{eq:quadrupole} hold for any in-plane assembly of paramagnetic beads. Applying these formulas to our 2$\times$2 structure we get back \eqref{eq:force_2x2_theta1_rearranged}.

\subsection{Critical rotation frequency}\label{sec:critical_rotation_frequency}
For co-rotation with the field, the magnetic torque (Eq.~\ref{eq:dipolar_torque_diamond_config}) is precisely balanced by the viscous torque (Eq.~\ref{eq:exp_torque}).
The maximum frequency our particle cluster can achieve is reached at $\vec{\tau}_\mathrm{exp} = -\vec{\tau}_\mathrm{dipole,max}$ and thus given by
\begin{equation}
    f_\mathrm{c} = \frac{\omega_\mathrm{c}}{2\pi} = \frac{(9+\sqrt{3})}{5184}\frac{\mu_0\chi^2H^2}{\pi \eta f(h)}
\end{equation}
where $\omega_\mathrm{c}=\frac{\mathrm{d}\alpha}{\mathrm{d}t}$ is the critical rotation speed.
For the values $\mu_0=\SI{1.26}{\micro\newton\per\ampere\squared}$, $\chi=0.8825$, $H=\SI{0.74}{\kilo\ampere\per\meter}$ $\eta=\SI{1.0}{\milli\pascal\second}$, and $f(h)=2.78$, we get $f_\mathrm{c}=\SI{1.3e2}{\milli\hertz}$ (Fig.~\ref{fig:fig2}).

\subsection{Forces for a shape-changing 2$\times$2 structure.}
To calculate the magnetic force experienced by a shape-switching $2\times2$ structure, i.\,e. a change in only $\theta$ while keeping $\alpha$ fixed, we project the magnetic forces $\vec{F}$ onto the soft reconfiguration mode $\vec{m}=\frac{1}{2}(1,0,0,-1,-1,0,0,1)$ (Fig.~\ref{fig:si-fig3}c).

For the \textbf{experimental data}, we again use the fact that the magnetic force can be inferred from the drag force (Eq.~\ref{eq:drag}) and find: 
\begin{equation}
    \begin{split}
        F_\text{$\theta$} &= \vec{F}\cdot\vec{m} = 6\pi\eta rf(h)\vec{v}\cdot\vec{m}\\
        &= 12\pi\eta r^2f(h)\left(\frac{\mathrm{d}(\cos{(\frac{\theta}{2})})}{\mathrm{d} t}-\frac{\mathrm{d} (\sin{(\frac{\theta}{2}))}}{\mathrm{d} t}\right) ,
    \end{split}
    \label{eq:force_2x2_theta_2_exp}
\end{equation}
where $\vec{v}=\frac{d\vec{r}}{dt}$. This result is plotted Fig.~\ref{fig:fig3}e.

For the \textbf{dipole-based model}, we can find the force acting on particle $i$ as $\vec{F}_i=(\partial V_{2\times2}/\partial l_i)\hat{e}_r$ where $l_i$ is now the radial displacement of particle $i$, as in the soft reconfiguration mode the particles are only moving radially. We can then calculate the sum of the forces in the direction of the reconfiguration mode as
\vspace{5mm}
\begin{equation}
    \begin{split}
        F_\text{dipole}&= \vec{F}\cdot\vec{m}= \frac{1}{2r}\left(\frac{\partial V_{2\times2}}{\partial(\sin{(\frac{\theta}{2})})} - \frac{\partial V_{2\times2}}{\partial(\cos{(\frac{\theta}{2})})}\right)\\
        &= -\frac{\mu_0m^2}{32\pi r^4}\Bigg[12\Bigg(\sin^2(\alpha)\sin{\Big(\frac{\theta}{2}\Big)}-\cos^2(\alpha)\cos\Big(\frac{\theta}{2}\Big)\Bigg)\\
        &\quad+\frac{3}{16}\Bigg(\frac{3\cos^2(\alpha)-1}{\cos^4\big(\frac{\theta}{2}\big)}-\frac{3\sin^2(\alpha)-1}{\sin^4\big(\frac{\theta}{2}\big)}\Bigg)\Bigg],
    \end{split}
    \label{eq:force_2x2_theta_2_model}
\end{equation}
where $\vec{F}=\frac{1}{2r}\Big(\frac{\partial V_{2\times2}}{\partial \sin{\frac{\theta}{2}}},0,0,\frac{\partial V_{2\times2}}{\partial \cos{\frac{\theta}{2}}},-\frac{\partial V_{2\times2}}{\partial \sin{\frac{\theta}{2}}},0,0,-\frac{\partial V_{2\times2}}{\partial \cos{\frac{\theta}{2}}}\Big)$. This is plotted in Fig.~\ref{fig:fig3}f.

Upon a complete shape change, $\theta$ switches between $\pi/3$ and $2\pi/3$. For constant $\alpha$, we note that a shape change always involves overcoming an energy maximum (Fig.~\ref{fig:si-fig4}).
We can set the force in Eq.~\ref{eq:force_2x2_theta_2_model} equal to zero and use the trigonometric identities $\sin^2(\alpha)=\frac{1}{2}-\frac{1}{2}\cos(2\alpha)$ and $\cos^2(\alpha)=\frac{1}{2}+\frac{1}{2}\cos(2\alpha)$ to find the value of $\theta$ where the force flips sign. At this sign flip, $\alpha$ is related to $\theta$ by
\begin{equation}
    \alpha = \pm\frac{1}{2}\arccos\left(\frac
    {\begin{aligned}
    &6\Big(\cos\big(\frac{\theta}{2}\big)-\sin\big(\frac{\theta}{2}\big)\Big)\\
    &\quad+\frac{3}{32}\Big(\frac{1}{\sin^4\big(\frac{\theta}{2}\big)}-\frac{1}{\cos^4\big(\frac{\theta}{2}\big)}\Big)
    \end{aligned}}
    {\begin{aligned}
    &-6\Big(\cos\big(\frac{\theta}{2}\big)+\sin\big(\frac{\theta}{2}\big)\Big)\\
    &\quad+\frac{9}{32}\Big(\frac{1}{\sin^4\big(\frac{\theta}{2}\big)}+\frac{1}{\cos^4\big(\frac{\theta}{2}\big)}\Big)
    \end{aligned}}
    \right),
    \label{eq:maximum_V_location}
\end{equation}
which happens at $\theta=\frac{\pi}{2}$ for $\alpha=\frac{\pi}{4}$ and then steeply decreases approaching $\theta=\frac{\pi}{3}$ for $\alpha\rightarrow\frac{\pi}{2}$ (for the positive case, see Fig.~\ref{fig:si-fig4}d).

\bibliography{references}